\documentclass{article}
\usepackage[left=30mm,right=30mm,top=30mm,bottom=30mm]{geometry}
\usepackage{graphicx}
\usepackage{amsmath,amssymb,amsthm}
\usepackage{amsthm}
\usepackage{amssymb,amsmath,mathrsfs,enumerate}
\usepackage{amssymb,amsmath,mathrsfs,enumerate}

\newtheorem{lemma}{Lemma}[section]

\newtheorem{proposition}{Proposition}[section]
\usepackage{graphicx}
\usepackage{hyperref}
\usepackage[
    backend=biber,
    style=numeric,
    sorting=none
]{biblatex}

\usepackage{mathrsfs}
\usepackage{subcaption}
\usepackage{microtype}
\usepackage{placeins}
\usepackage{booktabs}
\usepackage{authblk}
\usepackage{xcolor} 
\usepackage[normalem]{ulem}

\numberwithin{equation}{section}

\usepackage[
    backend=biber,
    style=numeric,
    sorting=none
]{biblatex}
\title{Self-gravitating photon shells\\ with a non-vanishing cosmological constant}
\author[1]{Ido Ben-Dayan}
\author[1]{Nasser Mfouapon Youssouf}
\author[2]{David Fajman}
\author[3]{Gilbert Weinstein}

\affil[1]{Department of Physics, Ariel University, Ariel 40700, Israel}
\affil[2]{Faculty of Physics, University of Vienna, Vienna, Austria}
\affil[3]{Department of Physics and Department of Mathematics, Ariel University,
Ariel 40700, Israel}

\affil[ ]{\texttt{nasser.mfouapon@msmail.ariel.ac.il}}

\date{}

\begin{document}
\maketitle
\begin{abstract}
We study static, spherically symmetric solutions of the massless Einstein-Vlasov system in the presence of a non-vanishing cosmological constant (CC), $\Lambda$. The main objective is to determine how the CC influences the characteristic features of the solutions, including shell formation and matter compactness. Numerical investigations indicate that a positive CC promotes shell formation. In particular, configurations that do not form shells in the asymptotically flat case may undergo a transition to compactly supported shell solutions when $\Lambda>0$ is sufficiently large. A positive CC relaxes the extreme parameter regime required in the asymptotically flat case to obtain a relativistic shell. In contrast, increasingly negative values of the CC tend to suppress the shell and may drive the system toward a critical transition to a non-shell configuration. Our results further suggest that negative values of the CC are associated with increasing compactness and changes in shell profile, whereas positive values of $\Lambda$ reduce the maximum compactness and modify the shell width. Moreover, the existence of globally regular solutions with compactly supported matter quantities requires the positive CC to be sufficiently small since, for large values, spacetime approaches the cosmological horizon at a finite radius.
\end{abstract}
\clearpage

\section{Introduction} \label{s:intro}
Since its formulation by Albert Einstein in 1915, General Relativity has provided the fundamental framework for describing gravitation as a manifestation of spacetime geometry. In this theory, matter determines the curvature of spacetime through Einstein's field equations, while the resulting geometry governs the motion of matter and radiation. This interplay between matter and geometry has led to remarkable predictions of modern physics, including black holes, gravitational waves, gravitational lensing, and the large-scale dynamics of the universe. Understanding the behavior of self-gravitating matter therefore remains one of the central problems in Mathematical Relativity. To describe self-gravitating systems, Einstein's field equations (EFE) must be accompanied by a suitable matter model via the energy-momentum tensor. Depending on the physical setting, several models have been intensively studied, including perfect fluids, scalar fields, electromagnetic fields, and kinetic descriptions of matter \cite{andreasson2011einstein,buchdahl1959general,chrusciel2004einstein}. Among these, the Einstein-Vlasov system provides one of the fundamental models for describing collisionless particles that interact only through gravity \cite{rein1999static,rein1993smooth,rein1994static}.
Because collisions are neglected, the model is ideal for astrophysical systems in which the mean free path of the constituent particles is significantly larger than the characteristic size of the system. Typical applications include galaxies (here the mass points are individual stars in the galaxy), galaxy clusters, globular clusters, and other large-scale gravitational phenomena where the collisionless approximation provides a reasonable physical description.

Depending on the physical properties of the particles, the Einstein-Vlasov system exhibits a broad variety of solutions \cite{andreasson2011einstein, rein1999static,rein1993smooth,rein1994static,andreasson2007static, andreasson2017models,ramming2013spherically}. Of particular interest are static, spherically symmetric configurations, which describe equilibrium states where the particle distribution and spacetime geometry remain time-independent. For massive particles, the existence of globally regular static solutions with finite ADM mass and compactly supported matter has been extensively studied, both analytically and numerically. In contrast, the massless Einstein–Vlasov system presents a different mathematical structure. Since the particles follow null geodesics, static configurations with compact support exist only in highly relativistic regimes, where the gravitational field is sufficiently strong to confine the particles through their own gravitational interaction \cite{andreasson2017models,akbarian2014critical}.

The first numerical evidence for such configurations was obtained by Akbarian and Choptuik \cite{akbarian2014critical}, and their existence was later established rigorously by Andr{\'e}asson, Fajman, and Thaller \cite{andreasson2017models}. These solutions describe self-gravitating photon shells and are closely related to Wheeler’s concept of \textit{Geons}, namely singularity-free localized configurations held together by their own gravitational field \cite{anderson1997gravitational, wheeler1955geons}. A remarkable feature distinguishing photon shells from their massive counterparts is the existence of a relativistic lower bound for the compactness,  
\begin{equation} \label{lob}
 \sup_{r} \frac{2m(r)}{r} \geq \frac{4}{5},
\end{equation}
while remaining below the Buchdahl bound $8/9$ \cite{buchdahl1959general}. Consequently, static photon shells exist only in strongly relativistic spacetimes.

Following the construction of the globally regular static solution, Einstein–Vlasov theory has been extended in several important directions. In the massless setting, the existence of the photon shells with finite mass and compact support surrounding a black hole was established analytically and numerically \cite{andreasson2021existence}. This solution exhibits a vacuum region separating the event horizon from the matter shell with the inner radius of the shell lying outside the black hole's photon sphere. Another significant extension concerns the inclusion of the electromagnetic interaction.
For the massive charged particles, a steady state of the spherically symmetric Einstein–Vlasov–Maxwell system has been constructed \cite{andreasson2009sharp,andreasson2009numerical,thaller2019existence}, culminating in the recent analytical construction of Reissner–Nordström-type black holes with surrounding shells of charged collisionless matter \cite{fajman2025charged}. Beyond spherical symmetry, considerable progress has also been achieved in the numerical construction of axisymmetric Einstein–Vlasov solutions, motivated by the fact that many astrophysical systems, such as galaxies and accretion disks, cannot be accurately described within the assumption of spherical symmetry \cite{ames2016axisymmetric,ames2019cosmic,shapiro,shapiro1993relativistic}. However, these investigations have so far been restricted to massive particles, and extending the theory to the axisymmetric configurations of massless particles is an open problem. 

One particularly important extension is the inclusion of a non-vanishing CC into the EFE. Besides its mathematical interest, the CC plays an important role in Cosmology and theoretical Physics. A positive CC is consistent with the observed accelerated expansion of the universe and gives rise to the asymptotically de Sitter spacetime \cite{ringstrom2013topology}, whereas a negative CC leads to the asymptotically anti-de Sitter spacetime, which plays a central role in mathematical Physics through the AdS/CFT correspondence \cite{hawking1999charged}. From the geometric perspective, the CC alters the large-scale structure of the spacetime and therefore influences the gravitational interaction governing the self-gravitating system. Consequently, it is natural to investigate how the presence of a CC affects the existence and qualitative properties of static solutions of the Einstein–Vlasov system. The CC may also be interpreted as effective vacuum energy. Consider, for instance, a scalar field $\phi$ with potential energy $V(\phi)$. In a vacuum configuration, corresponding to the lowest energy state, i.e., at $\phi= \phi_0$, with $V'(\phi_0) = 0$, the energy-momentum tensor reduces to $T_{\alpha \beta} = - V(\phi_0)g_{\alpha\beta}$, which is equivalent to that of a cosmological constant with $\Lambda = 8 \pi \rho_{vac}$. Likewise, quantum vacuum fluctuations also contribute an effective vacuum energy that can be incorporated into the EFE through the CC \cite{carroll2001cosmological}. These interpretations further motivate the study of self-gravitating systems in spacetime with $\Lambda \neq 0$ where the vacuum structure itself influences the geometry and, consequently, the behavior of collisionless matter. 

Recent advances in cosmology further increase the motivation for studying non-trivial configurations, specifically those constructed from massless fluctuations. In the Early Universe, conditions were very different from the present day. According to the leading paradigm of Inflation or its alternatives \cite{Planck:2018nkj,Planck:2018jri,Lehners:2010fy,Ben-Dayan:2013fva,Ben-Dayan:2016iks,Ben-Dayan:2018ksd,Artymowski:2019jlh,Artymowski:2020pci,Ben-Dayan:2023rlj}, quantum fluctuations sourced the beginning of structure formation, forming over-densities and under-densities in the primordial plasma. Structure was then formed via the Jeans gravitational instability. These quantum fluctuations induce scalar/density perturbations of the gravitational potential, and tensor perturbations, i.e. gravitational waves (GW). Since these perturbations are nearly gaussian, they are with zero mean and the most important observable is the variance of each, i.e. the ''scalar and tensor spectra''. These in turn leave an imprint on the cosmic microwave background radiation (CMB). They affect the temperature anisotropies and the polarization of the CMB. The spectra in principle should span $60$ e-folds, or 26 decades of wavenumbers/frequencies \cite{Ben-Dayan:2019gll, Ben-Dayan:2025bqd}. 

Let us summarize briefly the observational status.
Up-to-date measurements directly measured only four decades of wavenumbers of scalar fluctuations corresponding roughly to $10^{-4}\leq k \leq 1 Mpc^{-1}$, constraining the amplitude to be $A_s\simeq 10^{-9}$ \cite{Planck:2018nkj,Planck:2018jri,Ben-Dayan:2024uvx,AtacamaCosmologyTelescope:2025blo} Considering energy distortions of the CMB, there is a weaker constraint of $A_s\leq 10^{-5}$ on wavenumbers of $1\leq k \leq 10^4 Mpc^{-1}$, \cite{Mather:1993ij}. If the scalar spectrum reaches $A_s\lesssim 1$, then primordial black holes (PBH) should form \cite{Carr:1974nx}. Beyond the theoretical curiosity, PBH are a topic of recent intense research as they may have been observed by LIGO, and are viable dark matter candidates with built in only gravitational interactions, predicting null detection in all other probes \cite{Carr:2023tpt}. The absence of detection of PBH so far gives a weak constraint across the scalar spectrum of $A_s\lesssim 1$. 

The tensor or GW spectrum is not as constrained.  On CMB scales, there is an upper bound at a single pivot scale, $k\simeq 0.05 Mpc^{-1}$ which is about $A_t\lesssim 10^{-11}$ \cite{Planck:2018nkj,Planck:2018jri,BICEP:2021xfz}. LIGO has put a  bound that is $8$ orders of magnitude weaker at $f\sim 20-100Hz$ \cite{Ben-Dayan:2019gll}. Finally, a recent measurement by NANOGrav suggests a stochastic GW spectrum has been observed at frequencies $10^{-9}-10^{-8} Hz$. The origin of the signal is unclear and many ideas have been put forward, attributing it to a primordial or astrophysical origin \cite{NANOGrav:2023gor,NANOGrav:2023hvm}. On the theoretical front even less is known. The fate of a large tensor fluctuation is unclear. Will it form a PBH? Or perhaps some other configuration like a Geon which will be metastable? Or just disperse? \cite{anderson1997gravitational,wheeler1955geons,PhysRevLett.133.041401} We envision the following scenario: Say the physical processes in the Early Universe resulted in a "large" GW spectrum, how did that spectrum evolve? Did the GW form compact metastable objects or PBH? Did these objects survive until today? What are the astrophysical imprints of such objects? Can we detect these imprints? Since the topic of forming a gravitational Geon and its stability is mathematically challenging \cite{anderson1997gravitational,Bae:2020avv}, we currently consider a toy model—the massless Einstein-Vlasov system—and we can try addressing similar questions. In this manuscript we demonstrate the existence of a spherically symmetric photon shell solution in the presence of a CC, which brings us a step closer towards a more realistic scenario regarding the Early Universe.

The study of the Einstein–Vlasov system with a non-vanishing CC has also attracted considerable attention. For massive particles, the existence of globally regular static solutions with compactly supported matter has been established for both positive and negative values of CC, with the matter region matched to Schwarzschild-de Sitter or Schwarzschild-anti-de Sitter vacuum exteriors \cite{andreasson2015static}. However, the corresponding theory for massless particles remains unexplored. In particular, the quantitative influences of $\Lambda$ on shell compactness, photon-shell formation, and the geometric properties of matter support have not been systematically investigated, thereby constituting the principal motivation for this work. 
In this paper, we present a systematic numerical study of static spherically symmetric solutions of the massless Einstein-Vlasov system with a non-vanishing CC. We investigate how the CC influences shell formation, the geometry of the matter support, and the matter compactness. We show that a positive $\Lambda$ promotes shell formation by relaxing the extreme parameter regime required in the asymptotically flat case. In contrast, a negative $\Lambda$ suppresses shell formation but simultaneously produces increasingly compact shells as the critical non-shell regime is approached. We further examine the dependence of the compactness on the CC and provide a first-order analytical interpretation of the observed numerical behavior.
The remainder of the paper is organized as follows: In Section \ref{sec2}, we introduce the notation and the static spherically symmetric massless Einstein-Vlasov system with a nonvanishing CC. After specifying the suitable ansatz of the distribution function, the governing integro-differential equation is derived. Section \ref{se3} is devoted to the numerical results on the characteristic properties of a static photon shell with particular emphasis on shell formation and matter compactness. Section \ref{ford} establishes a first-order perturbative analysis that explains the qualitative effect of the CC on the characteristic function governing the matter support. 

\section{Massless Einstein-Vlasov system \label{sec2}} 
In this section we introduce the static spherically symmetric Einstein-Vlasov system with nonvanishing $\Lambda$. The presentation closely follows the formulation developed for the Einstein-Vlasov system in spherical symmetry and its extension to spacetimes with a CC \cite{andreasson2017models, andreasson2015static}. 
The Einstein-Vlasov system describes the evolution of a collisionless ensemble of particles interacting only through gravitation. Let $(M, g_{\alpha\beta})$ be a four-dimensional Lorentzian manifold equipped with local coordinates $x^{\alpha}$ and $TM$ be the tangent bundle $TM$ with incuded coordinates $(x^{\alpha}, p^{\beta})$. Since the particles considered here are massless, their trajectories are future-directed null geodesics, and the distribution function is defined on the corresponding mass shell
\begin{equation}
\mathscr{P M}    := \{ (x^{\alpha}, p^{\beta}) \in TM: \ g_{\alpha \beta} p^{\alpha} p^{\beta} =0, \  p^{0}> 0 \}.
\end{equation}
 The distribution function $f(x,p)$ is constant along the characteristics of the geodesic flow and therefore satisfies the static Vlasov equation:
\begin{equation} \label{veq}
   \frac{p^{a}}{p^0}  \partial_{x^{a}} f - \frac{1}{p^0} \Gamma^{a}_{\nu \gamma} p^{\nu} p^{\gamma} \partial_{{p^{a}}} f = 0
\end{equation}
 where the Latin indices $(a,b)$ run from $1$ to $3$ while Greek letters run from $0$ to $3$.
To study static configurations, we assume spherical symmetry and consider the metric 
\begin{equation}\label{metric}
ds^2 = -e^{2\mu(r)} dt^2 + e^{2\lambda(r)} dr^2 + r^2 (d\theta^2 + \sin^2 \theta\, d\psi^2),
\end{equation}
where $r\in [0,\infty)$, $\theta \in [0,\pi]$ and {$\psi \in [0,2\pi]$}. 
In the units where the gravitational constant $G$ and the speed of light $c$ are chosen to be equal to $1$, the Einstein field equations in the presence of a CC are
\begin{equation} \label{eq1}
    G_{\alpha \beta} + \Lambda g_{\alpha \beta} = 8 \pi  T_{\alpha \beta}
\end{equation}
which reduce, under the above symmetry assumptions, to the system
\begin{align}
e^{-2\lambda} (2r\lambda^{\prime} - 1) + 1-\Lambda r^2 &= 8\pi r^2 \rho,  \label{00} \\
e^{-2\lambda} (2r\mu^{\prime} + 1) - 1+\Lambda r^2 &= 8\pi r^2 p,  \label{rr} \\
\mu^{\prime \prime} + (\mu^{\prime} - \lambda^{\prime})\left( \mu^{\prime} + \frac{1}{r} \right) &= (8\pi p_T-\Lambda) e^{2\lambda}, 
\end{align}
where $\rho$,\ $p$, and $p_T$ denote the energy density, the radial pressure, and the tangential pressure,
respectively. A prime denotes differentiation with respect to $r$.

Although the spacetime metric is expressed in Schwarzschild coordinates, it is convenient to reformulate the Vlasov equation in Cartesian momentum variables. This transformation considerably simplifies both the characteristics equations and the expressions for the matter quantities. Following Rein \cite{rein1992global}, we introduce the variables
 \begin{equation}
     v^a = p^a + (e^{\lambda}-1) x^a \delta_{bc} \frac{x^b p^c}{r^2}, \quad  |v| = \sqrt{\delta_{ab} v^a v^b}, \quad v_r = \frac{\delta_{ab} x^a v^b}{r}
 \end{equation}
in terms of which the matter quantities become
\begin{align}
    \rho(r) &=  \int_{\mathbb{R}^3} f(x,v) |v| \ dv^1 dv^2 dv^3 \label{mr1}\\
   p(r) &=  \int_{\mathbb{R}^3} \frac{f(x,v)}{ |v|} v_r^2 \quad dv^1 dv^2 dv^3 \label{mr2}\\
    p_T(r) &=  \frac{1}{2} \int_{\mathbb{R}^3} \left| \frac{x \times v}{r}\right|^2 \frac{f(x,v)}{ |v|} \quad dv^1 dv^2 dv^3.
\end{align}
The static Vlasov equation (\ref{veq}) then takes the form:
\begin{equation} \label{veq2}
\frac{v^a}{|v|} \partial_{x^a} f(x,v) - \frac{x^a |v|}{r}\mu^{\prime} \partial_{v^a} f(x,v) = 0.
\end{equation}
A fundamental property of the static system is the existence of two conserved quantities along the characteristics of the Vlasov equation:  the  energy
\begin{equation} \label{cq1}
E = e^{\mu} \zeta, 
\end{equation}
and the squared angular momentum
\begin{equation} \label{cq2}
 L=  |x|^2 \zeta^2 - (x \cdot v)^2, \qquad  \zeta = |v|.
\end{equation}
Since both quantities remain constant along particles' trajectories, every distribution function depending {only on $E$} and $L$ automatically satisfies the Vlasov equation (\ref{veq2}). Consequently, static solutions can be constructed by prescribing an appropriate ansatz for the distribution function. Throughout this work we adopt the {same} standard anisotropic ansatz {as in~\cite{andreasson2017models}}:

\begin{equation} \label{az}
f(E,L)=
\begin{cases}
\displaystyle
\left(1-\frac{E}{E_0}\right)^k(L-L_0)^\ell,
& E<E_0\ \text{and}\ L>L_0,\\[2mm]
0,&\text{otherwise}.
\end{cases}
\end{equation}
where $k \geq 0$, $\ell \geq -1/2$, $L_0 > 0$, and $E_0>0$. 
The cut-off energy $E_0$ is removed by introducing the auxiliary variable
\begin{equation} \label{cvy}
    y(r) := \ln (E_0) -\mu(r)
\end{equation}
which allows the matter quantities to be written solely as functions of $r$ and $y(r)$. Substituting the above ansatz into the definitions of $\rho$ and $p$ yields
\cite{andreasson2017models}
\begin{align} \label{matter}
\rho(r) 
&= 2\pi \ c_\ell\, r^{2\ell} 
\int_{\sqrt{\frac{L_0}{r^2}}}^{e^{y}} 
(1 - \zeta e^{-y})^{k}\, \zeta^{2}
\left[ \zeta^{2} - \frac{L_0}{r^{2}} \right]^{\ell + \tfrac12}
\, d\zeta \\
p(r) 
&= \frac{2\pi \ c_\ell}{2\ell + 3}\, r^{2\ell}
\int_{\sqrt{\frac{L_0}{r^2}}}^{e^{y}} 
(1 - \zeta e^{-y})^{k}\,
\left[ \zeta^{2} - \frac{L_0}{r^{2}} \right]^{\ell + \tfrac32}
\, d\zeta \\
p_T(r)
={}&
\pi c_{\ell} r^{2\ell}
\int_{\sqrt{L_0/r^2}}^{e^{y(r)}}
\left(1-e^{-y(r)}\zeta\right)^k
\left(\zeta^2-\frac{L_0}{r^2}\right)^{\ell+\frac12}
\left[
\zeta^2
-\frac{1}{2\ell+3}
\left(\zeta^2-\frac{L_0}{r^2}\right)
\right]\,d\zeta,
\end{align}
where
\begin{equation}
c_\ell 
=  \int_{0}^{1} \frac{s^{\ell}}{\sqrt{1-s}}\, ds.
\end{equation}

The quantities $\rho(r)$, $p(r)$, and $p_T(r)$ are continuously differentiable with respect to both $r$ and $y$, and their derivatives with respect to $y$ are monotonically increasing \cite{andreasson2015static}. These properties play an important role in the analytical study of the system.
The integration limits immediately imply that the matter distribution has an inner vacuum region; more precisely, matter vanishes whenever
\begin{equation}
r\leq R_0(\Lambda) = \sqrt{\frac{L_0}{e^{2y_0}+\frac{\Lambda L_0}{3}}}.
\end{equation}
To characterize the entire support of the matter distribution, Andr{\'e}asson et al. \cite{andreasson2015static} introduced the characteristic function
 \begin{equation} \label{gam}
\gamma(r)  := y(r) + \ln r -  \frac{1}{2} \ln L_0 =\ln (E_0) -\mu(r)+ \ln r -  \frac{1}{2} \ln L_0,
\end{equation}
whose sign completely determines the presence of matter: $\rho(r)$ and $p(r)$ {vanish} if and only if $\gamma \leq0$.  Consequently, the first zero of $\gamma(r)$ defines the inner radius $R_0$ of the shell, while the second zero determines its outer radius. This characteristic function $\gamma$ plays a central role in both the analytical existence proof and the numerical determination of the shell solutions. Integrating the Einstein equation \eqref{00} yields
\begin{equation} \label{aint}
    e^{-2\lambda(r)} = 1- \dfrac{\Lambda r^2}{3} - \dfrac{2 m(r)}{r}
\end{equation}
where
\begin{equation}
    m(r) = 4 \pi \int_{0}^{r} s^2 \rho(s,y(s)) ds
\end{equation}
is the  $\Lambda$-renormalized Hawking mass.
Substituting this relation into \eqref{rr} and  using the definition of $y(r)$ leads to the integro-differential equation,
\begin{equation} \label{ep}
    y'(r) = - \dfrac{1}{1- \dfrac{\Lambda r^2}{3} - \dfrac{2 m(r,y(r))}{r}} \left[ 4 \pi r p(r,y(r)) - \dfrac{\Lambda r}{3} + \dfrac{m(r,y(r))}{r^2} \right], \ \ \ y(0)=y_0
\end{equation}
which is coupled to the Hawking mass through the matter integrals. This equation serves as the starting point for both the analytical and numerical investigations carried out in the following section. For massive particles, the existence of globally regular solutions with compactly supported matter has been established for both positive and negative CC \cite{andreasson2015static}. Building upon this existence theory, the present work investigates how the CC quantitatively affects the compactness and relativistic properties of static photon shells.

\section { Static self-gravitating photon shells with non-vanishing CC \label{se3}}
\subsection{Characteristic properties in the absence of a CC}
\begin{figure}[htbp!]
    \centering
    \begin{subfigure}[b]{0.4\textwidth}
        \includegraphics[width=\textwidth]{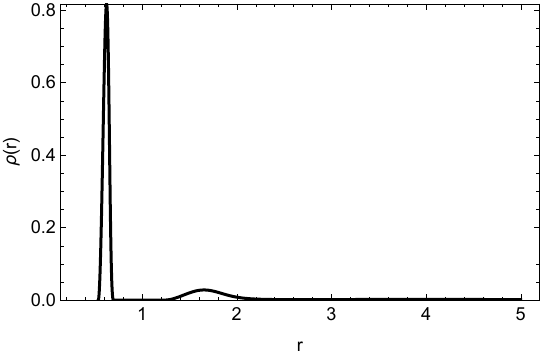}
        \caption{}
        \label{fig:subfig1}
         \end{subfigure} \ \ \ \ \ \
    \begin{subfigure}[b]{0.4\textwidth}
        \includegraphics[width=\textwidth]{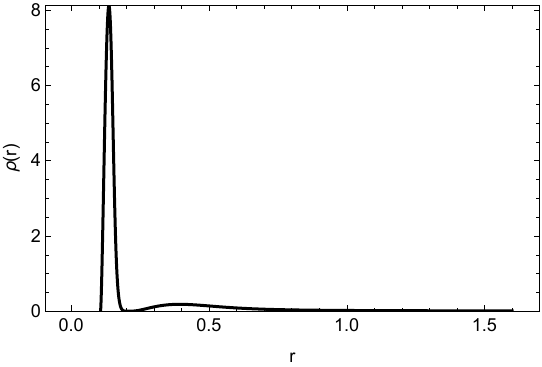}
        \caption{}
        \label{fig:subfig2}
    \end{subfigure}
   \caption{Energy-density profiles of compactly
supported photon shells in the asymptotically flat case. For ($k=0$, $\ell=0.5$, $y_0 = 0.51$, $L_0 = 0.8$) and ($k=0$, $\ell=0.1$, $y_0 = 0.74$, $L_0 = 0.05$), respectively.  \label{vp1}   }
\end{figure}

\begin{figure}[htbp!]
    \begin{subfigure}[b]{0.4\textwidth}
\includegraphics[width=\textwidth]{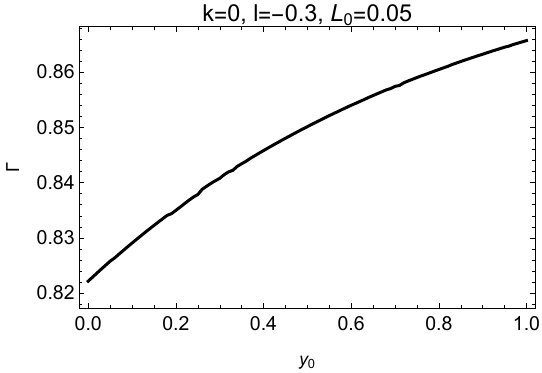}
        \caption{}
        \label{vp2a}
         \end{subfigure} \ \ \ \ \ \
    \begin{subfigure}[b]{0.4\textwidth}        \includegraphics[width=\textwidth]{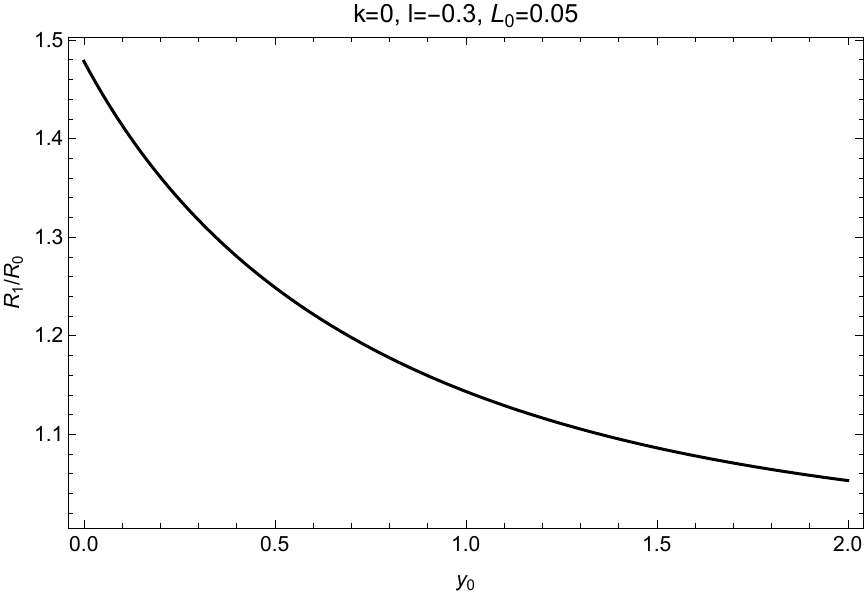}
        \caption{}
        \label{vp2b}
    \end{subfigure}
   \caption{Compactness $\Gamma$ (a) and shell-radius ratio $R_1/R_0$ (b) as functions of $y_0$.}
\label{vp2}   
\end{figure}

In this section, we first recall the characteristic properties of asymptotically flat shell solutions and then investigate how these properties are modified by the introduction of a nonvanishing CC.
We begin with a system that is regular at the center, i.e., $\lambda(0) = 0$ in the absence of a CC. Andreasson et al. proved that globally regular solutions exist whose matter distribution is compactly supported on an interval $[R_0, R_1]$  for sufficiently small $R_0$. Moreover, these solutions satisfy
\begin{equation}
\dfrac{4}{5} < \sup_{r \in [0,\infty)} \frac{2m(r)}{r} < \dfrac{8}{9},
\end{equation}
where $2m(r)/r$ is usually dubbed the compactness of the system. The lower bound implies that photon shells can only exist in a highly relativistic regime where the gravitational field is sufficiently strong to confine massless particles through their own self-gravity. Figure \ref{vp1} illustrates two typical examples of shell solutions. The matter distribution possesses compact support and is surrounded by vacuum. Consequently, the interior solution can be matched smoothly to the Schwarzschild exterior metric, producing a globally regular asymptotically flat spacetime for given parameters of the distribution function \cite{andreasson2017models}. In both cases the matter compactnesses are $0.85$ and $0.81$ for $(a)$ and $(b)$, respectively. 
The maximum compactness $\Gamma = \sup_{r} \frac{2m(r)}{r}$ depends on the central redshift parameter $y_0$, which measures the system's relativistic distortion. Figure \ref{vp2a} shows that for fixed ansatz parameters, $\Gamma$ increases as $y_0$ grows and remains below $8/9$. 
For fixed $L_0$, a highly compact thin shell is obtained by choosing $y_0$ sufficiently large. Indeed $R_0 \to 0$ as $y_0 \to \infty $ and the constructed shell satisfies
$R_1/R_0 \to 1$ as $R_0 \to  0$ as illustrated in Figure \ref{vp2b}.
The solutions composed of massless particles require larger values of $y_0$, indicating that the particles must be highly relativistic.

\subsection{ Shell existence with non-vanishing $\Lambda$ \label{sect4} }
Let us analyze the influence of the CC on shell formation and matter compactness. We define the first connected shell by its matter-support interval $[R_0,R_1]$. The numerical continuation of the ansatz may generate additional matter components beyond the first shell. To obtain an isolated single-shell configuration, we retain this component and match it $R_1$  to a Schwarzschild-(anti-)de Sitter vacuum exterior with mass parameter $M=m(R_1)$. Any outer humps displayed in the figures belong to the untruncated ansatz continuation.

It was shown in \cite{andreasson2017models} that the existence of a static photon-shell solution depends sensitively on the choice of the distribution-function parameters $k,\ell,y_0$, $L_0$.
In particular, shells arise for sufficiently small values of $\ell$ and sufficiently large values of $y_0$, indicating that highly relativistic configurations are required in the asymptotically flat case. These conditions are sufficient; their necessity is not established. This naturally raises the question of how these conditions are modified in the presence of $\Lambda$. We first investigate this issue numerically by varying the distribution function parameters and the value of the CC.
Our findings are that a negative $\Lambda$ suppresses shell formation, while a positive one enhances it.
\begin{figure}[htbp!]
    \centering
    \begin{subfigure}[b]{0.46\textwidth}
        \includegraphics[width=\textwidth]{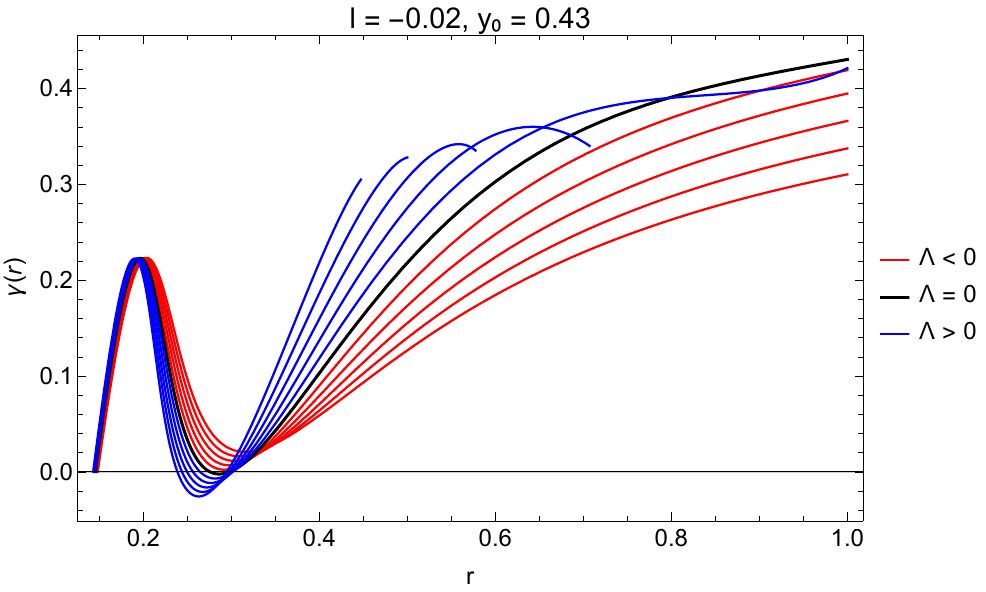}
        \caption{}
         \end{subfigure} \ \ \ \ \ \
    \begin{subfigure}[b]{0.46\textwidth}
\includegraphics[width=\textwidth]{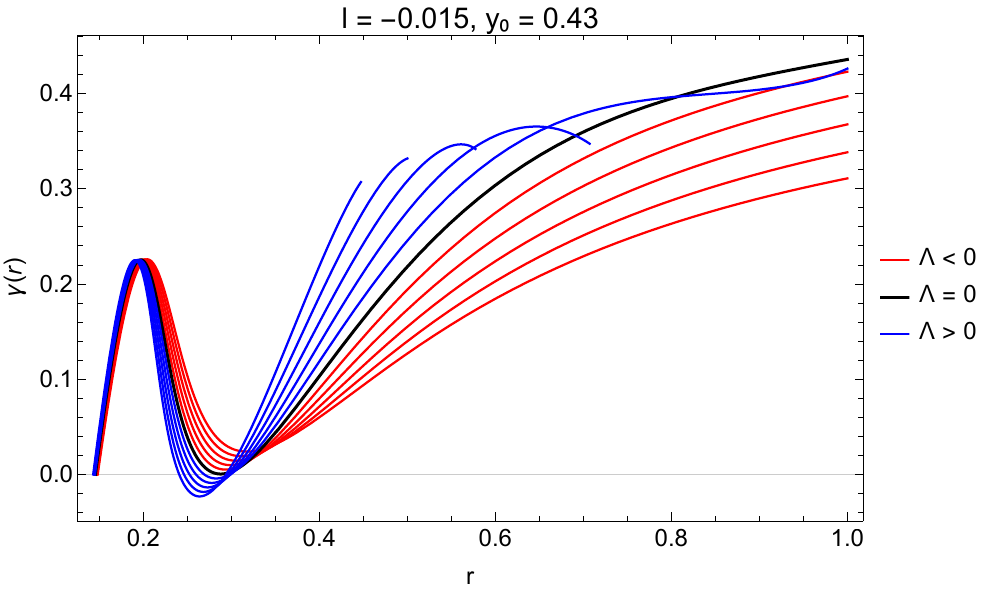}
\caption{}
    \end{subfigure} 
    \begin{subfigure}[b]{0.46\textwidth}
\includegraphics[width=\textwidth]{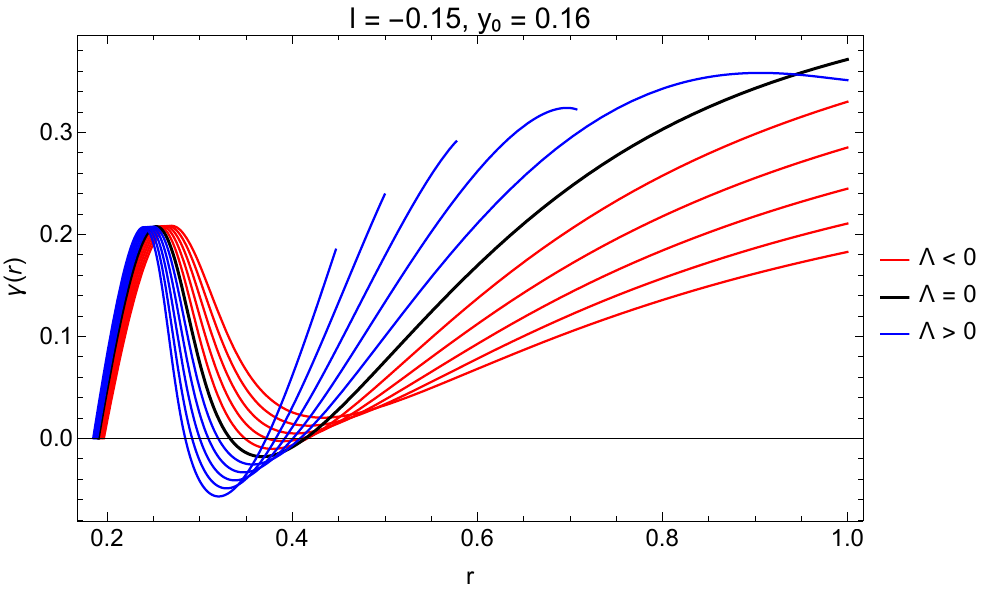}
        \caption{}
         \end{subfigure} \ \ \ \ \ \
    \begin{subfigure}[b]{0.46\textwidth}
\includegraphics[width=\textwidth]{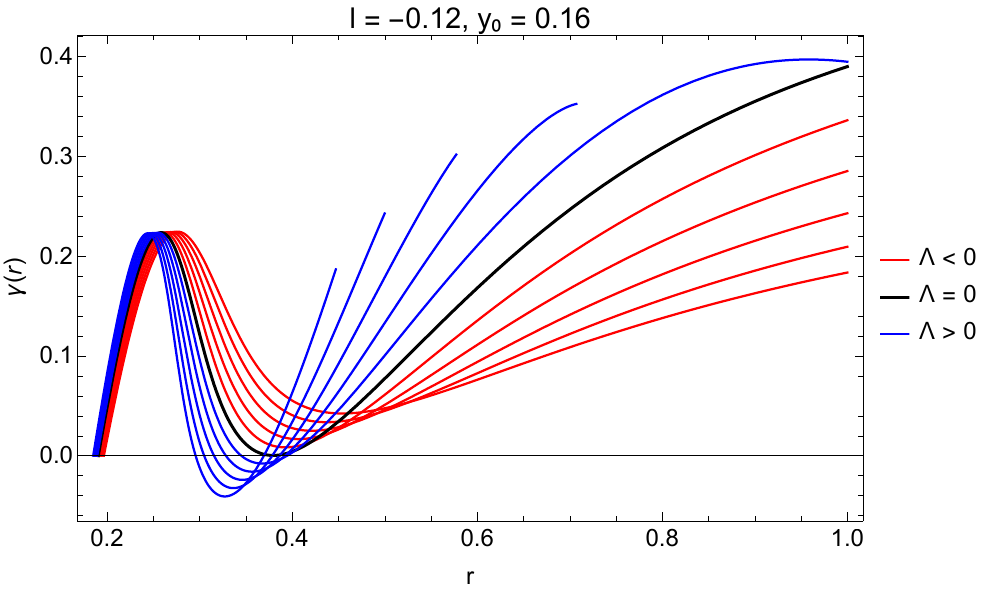}
\caption{}
    \end{subfigure} 
      \caption{ The characteristic function $\gamma$ as a function of $r$ for different values of $\Lambda \in [-5,5]$. The black curve corresponds to $\Lambda=0$, while the red and blue curves correspond to $\Lambda < 0$ and $\Lambda >0$, respectively. $k=0$, $L_0= 0.05.$}  \label{gamw2}
    \end{figure}

\begin{figure}[htbp!]
    \centering
    \begin{subfigure}[b]{0.46\textwidth}
        \includegraphics[width=\textwidth]{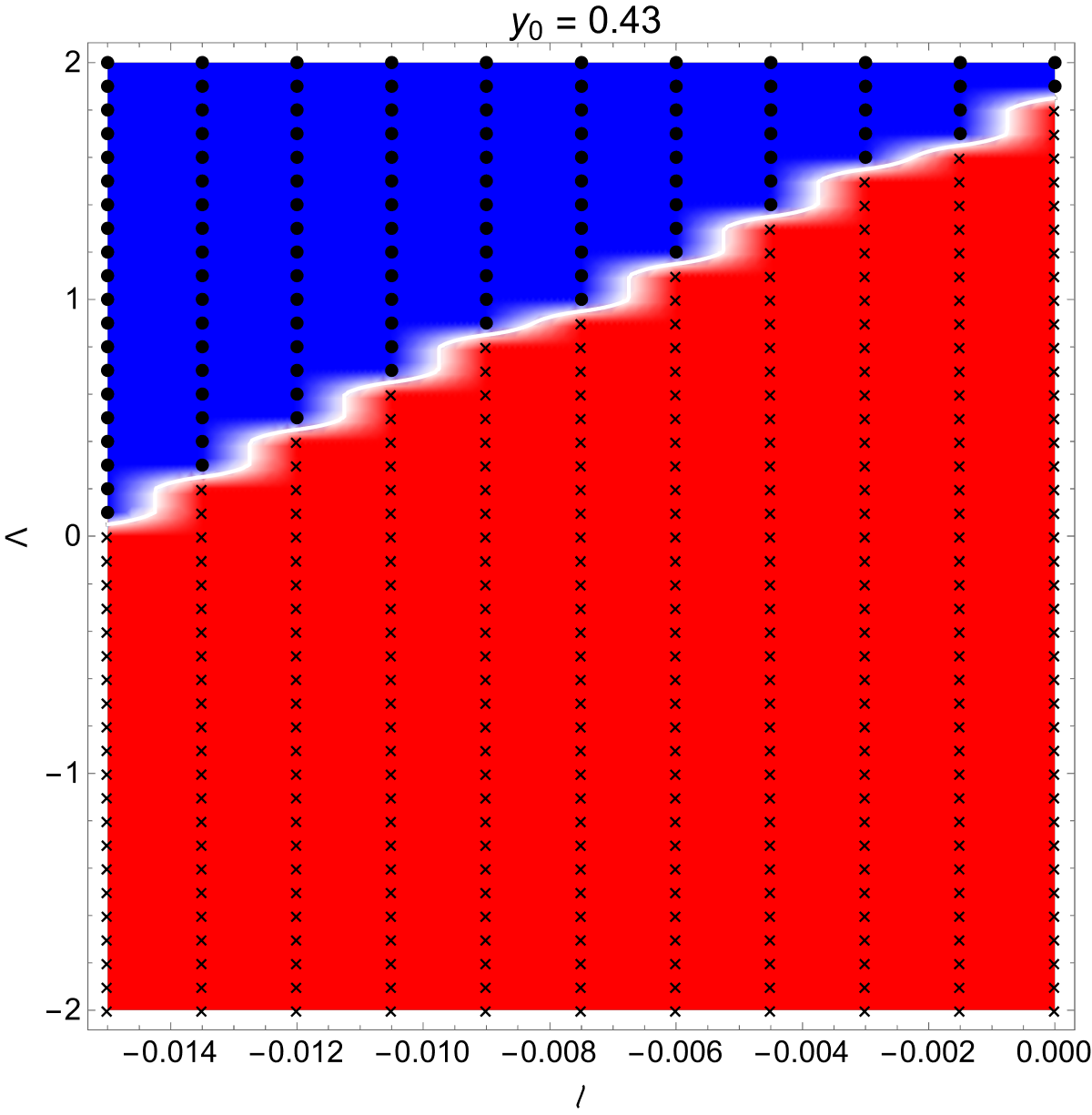}
        \caption{}
         \end{subfigure} \ \ \ \ \ \
    \begin{subfigure}[b]{0.46\textwidth}
\includegraphics[width=\textwidth]{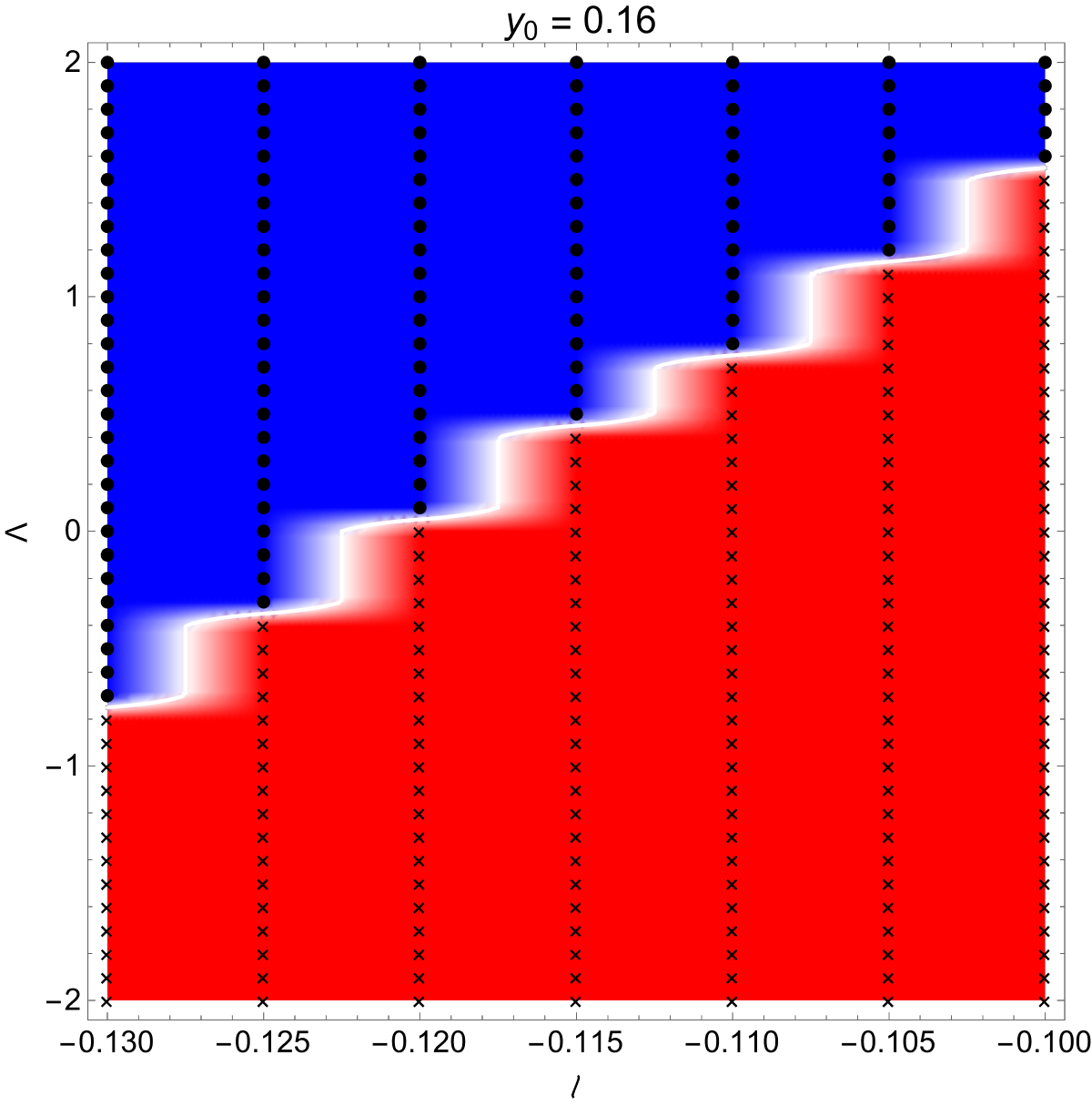}
\caption{}
    \end{subfigure} 
     \caption{ Phase diagrams in the $(\ell, \Lambda)$ plane. Red
regions ($\times$) indicate non-shell configurations; blue regions ($\bullet$) indicate shell configurations. $k=0$,  $L_0 = 0.05$.}  \label{phsd}
    \end{figure}

As $\Lambda$ decreases, the minimum of the characteristic function $\gamma(r)$ moves upward, eventually preventing the second zero required for a compactly supported shell. Conversely, a positive $\Lambda$ promotes shell formation by shifting the minimum of $\gamma(r)$ downward, thereby enhancing the range of parameters for which shell solutions exist. In particular, configurations that do not produce shells when $\Lambda = 0$  may develop a compactly supported shell once a sufficiently positive CC is introduced. Figure \ref{gamw2} illustrates the evolution of $\gamma (r)$ for several values of $\Lambda \in [-5,5]$ , while Figure \ref{phsd} summarizes these results through phase diagrams in the $(\ell, \Lambda)$ plane. We considered  the parameters $\ell = -0.02$ and $\ell = -0.015$ for $y_0= 0.43$; $\ell = -0.15$ and $\ell = -0.12$ for $y_0= 0.16$, keeping all other parameters fixed. These choices of $\ell$ for each $y_0$ correspond to the shell and non-shell configurations when $\Lambda = 0$, respectively (see the black curve). The numerical evidence clearly identifies two distinct regions: one admitting shells and another corresponding to non-shell configurations. Moreover, the critical value of $\Lambda$ separating these two regimes depends on the parameters of the distribution function.  
Similarly to the $\Lambda=0$ case, as $\ell$ increases, the formation of the shell becomes more difficult. Consequently, progressively larger values of $\Lambda$ are required for shell formation. 


\subsection{ Shell compactness }
\begin{figure}[htbp!]
    \centering
\includegraphics[width=1\textwidth]{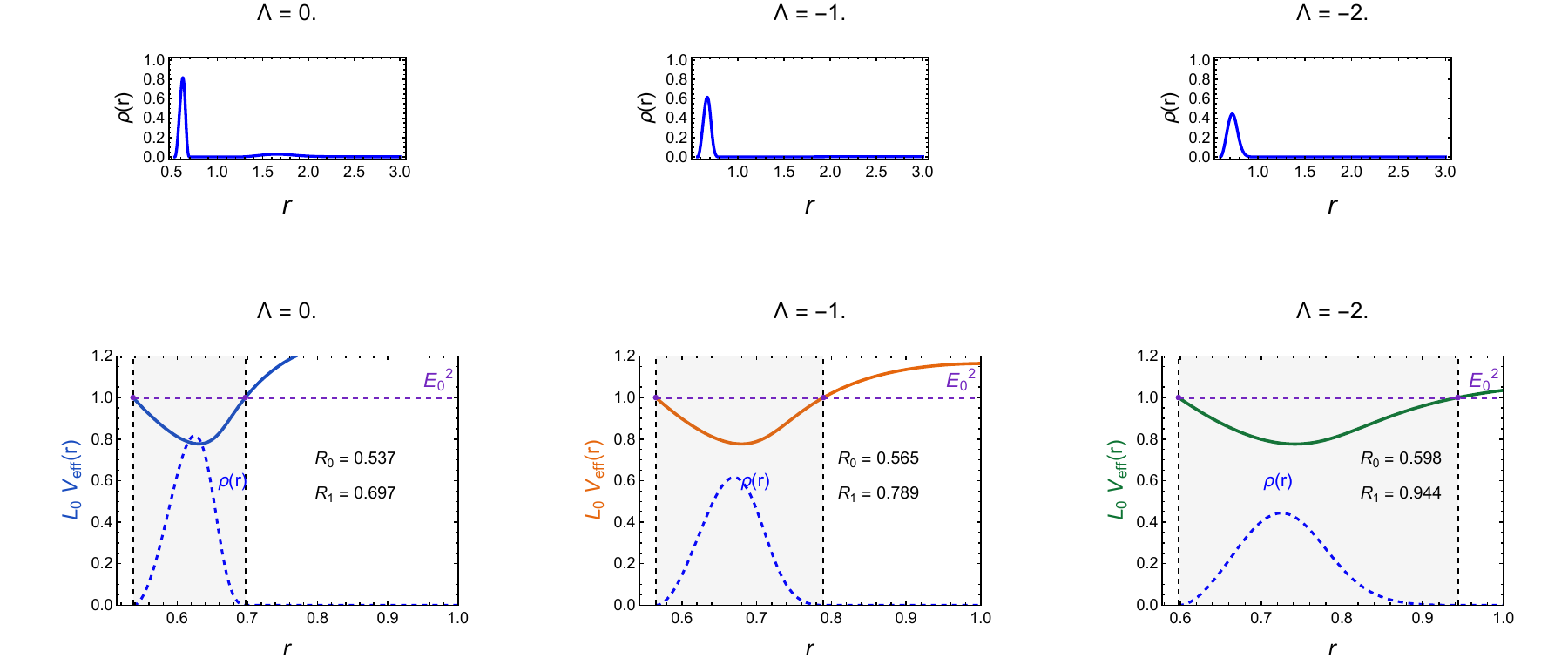}
    \caption{Energy density and effective potential as functions of r, with different values of  $\Lambda \leq0$ and for
    ($k=0$, $\ell=0.5$, $y_0=0.51$, $E_0=1$, and $L_0=0.8$).}
    \label{vpc}
\end{figure}

\begin{figure}[htbp!]
    \centering
\includegraphics[width=1\textwidth]{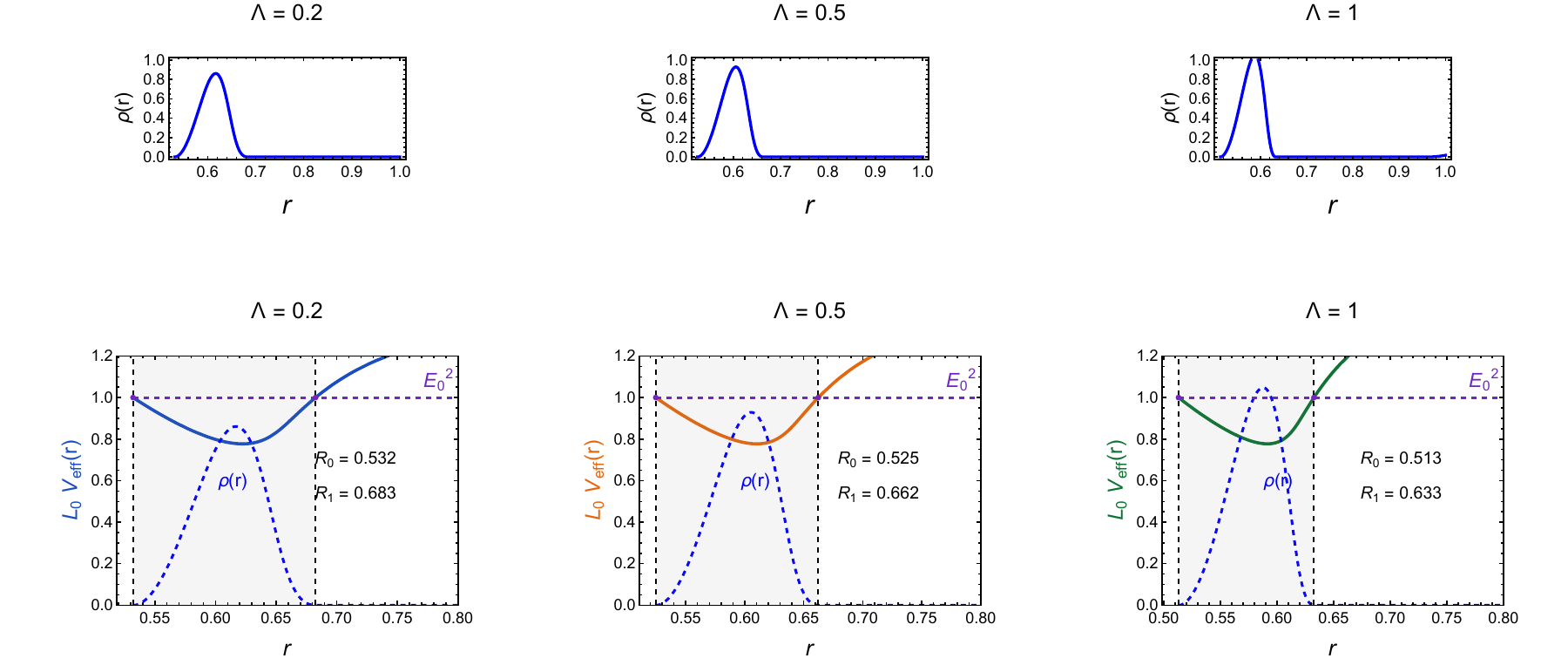}
    \caption{Energy density and effective potential for $\Lambda > 0$
    ($k=0$, $\ell=0.5$, $y_0=0.51$, $E_0=1$, and $L_0=0.8$).}
    \label{vpc2}
\end{figure}

\begin{figure}[htbp!]
    \centering
\includegraphics[width=0.6\textwidth]{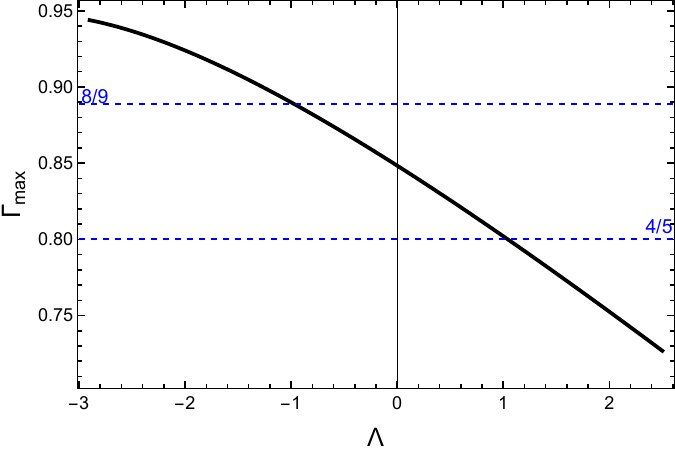}
    \caption{Matter compactness as a function of $\Lambda$ for ($k=0$, $\ell=0.5$, $y_0=0.51$, and $L_0=0.8$).}
    \label{CPN2}
\end{figure}

\begin{figure}[htbp!]
    \centering
    \begin{subfigure}[b]{0.46\textwidth}
\includegraphics[width=\textwidth]{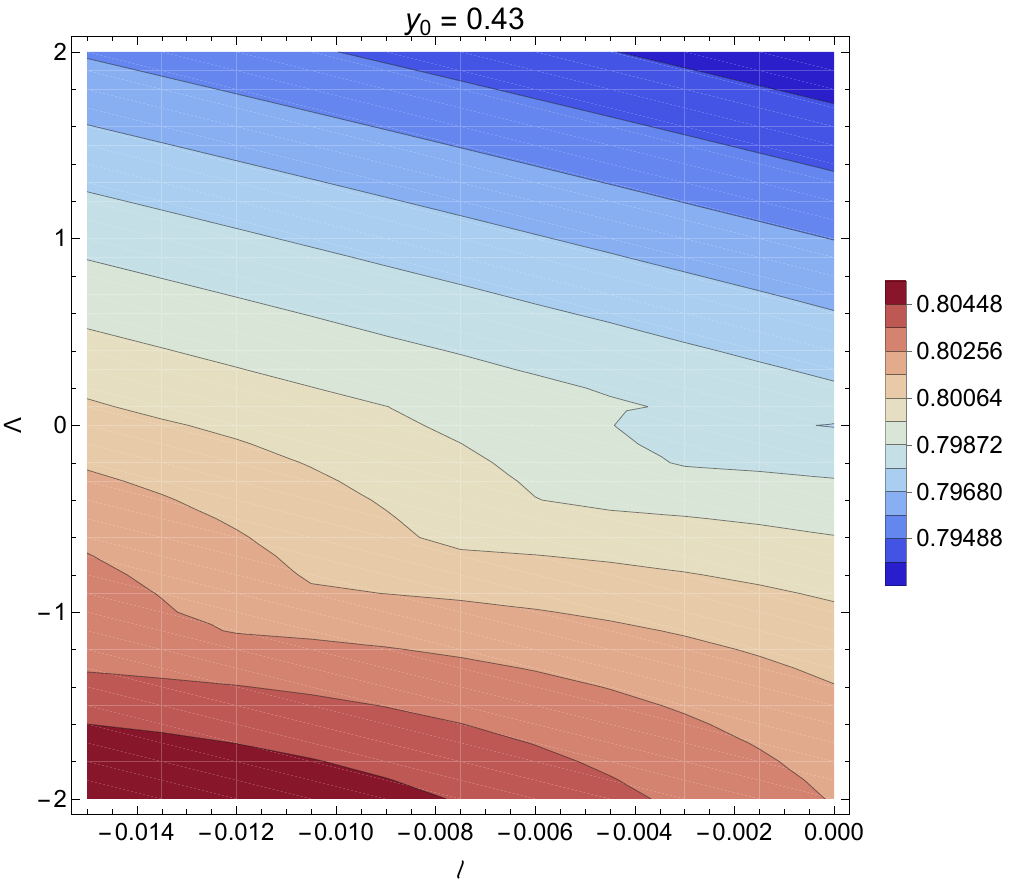}
        \caption{}
        \label{cp0}
         \end{subfigure} 
    \begin{subfigure}[b]{0.46\textwidth}
\includegraphics[width=\textwidth]{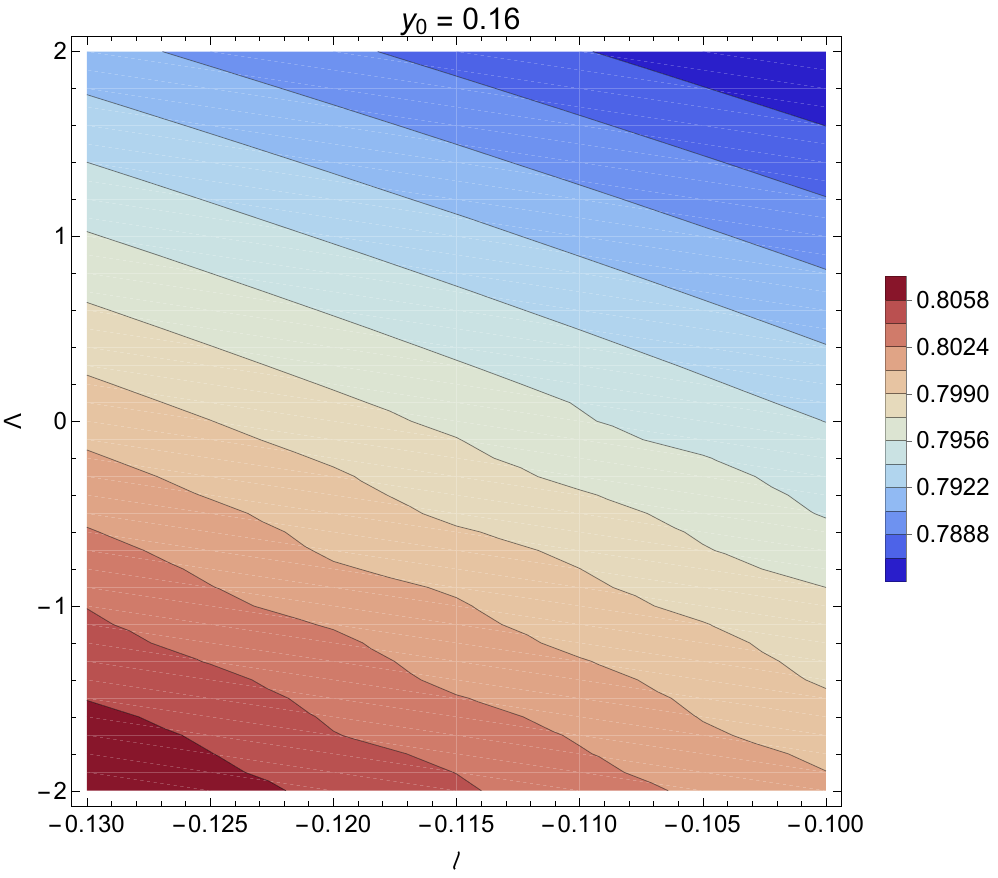}
\caption{}
    \end{subfigure} 
     \caption{Matter compactness in the $( \ell, \Lambda)$ plane. $k=0,  L_0 = 0.05$  }  \label{CPN}
    \end{figure}

 Besides determining whether shell solutions exist, the CC also modifies their geometric and physical properties. For fixed central data and distribution parameters negative values of the CC the first shell moves outward, broadens, and develops a lower density maximum.
 As $\Lambda$ decreases, the shell evolves toward a single, sharply localized peak, while its compactness increases. 
 These observations suggest that a negative CC strengthens the gravitational confinement of massless particles, leading to more compact configurations. This behavior is illustrated in Figures \ref{vpc} and \ref{CPN2}. Figure \ref{CPN2} shows that a shell solution exists with the compactness above the classical upper bound $2m/r > 8/9$.
Intuitively, this is expected, since the negative CC acts like an attractive effect that enhances the gravitational binding. The space acts like a box, with photons tending to reflect inward rather than escape to infinity. This behavior can be understood from the effective potential $V_{\mathrm{eff}}(r)$ experienced by null particles. For static, spherically symmetric spacetime, the radial motion of null geodesics is governed by
\begin{equation}
    V_{\mathrm{eff}}(r) =  \frac{e^{2 \mu(r)}}{r^2}
 \end{equation}
In the present Vlasov model, this quantity is directly related to the support of the matter distribution. Indeed, the condition $\gamma(r)>0$ associated with the allowed matter region can equivalently be written as 
\begin{equation} \label{ine}
    L_0 V_{\mathrm{eff}}(r) < E_0^2  
 \end{equation}
Consequently, the intersections of $L_0 V_{\mathrm{eff}}(r)$ with the energy level $E_0^2$ determine the boundaries $R_0$ and $R_1$ of the matter region. As $\Lambda$ becomes increasingly negative, the modification of the effective potential enlarges the radial interval satisfying this inequality, allowing the massless particles to orbit over a wider region and be trapped in a substantial portion of phase space. 
This is illustrated in Fig.\ref{vpc} where $L_0 V_{\mathrm{eff}}(r)$ is shown together with matter density. In particular, the outer boundary of the shell increases from $R_1 \simeq 0.697$ for $\Lambda =0$ to $R_1 \simeq0.944$ for $\Lambda= -2$. This provides a direct effective potential interpretation of the shell broadening observed for $\Lambda<0$.
 This behavior is qualitatively different when $\Lambda > 0$.
 In this case the existence theory requires the positive CC to remain sufficiently small in order for globally regular solutions with compact matter support to exist. Indeed, in the limit $R \rightarrow \frac{1}{\sqrt{\Lambda}}$, the system approaches the cosmological horizon \cite{andreasson2015static}.
 As $\Lambda$ increases, the outer radius of the shell moves toward the cosmological horizon, and the shell width and the maximum compactness decrease. For fixed central data and distribution parameters, increasing the cosmological constant shifts both boundaries of the first photon shell inward and reduces its radial thickness while increasing the peak energy density.
 Our numerical results further indicate that, for sufficiently small positive $\Lambda$, the characteristic lower bound $2m/r \geq 4/5$ remains close to its asymptotically flat value, whereas larger positive values of $\Lambda$ produce a gradual decrease of the compactness. This behavior is illustrated in Figure \ref{vpc2} and Figure\ref{CPN2}.
In particular, the blue region in Figure \ref{CPN} and the region below the blue line in Figure \ref{CPN2} show that shell exists even when the compactness falls below the classical lower bound, with $2m/r \simeq 0.79 < 4/5$. 
As $\Lambda>0$ increases, the modification of the effective potential shrinks the radial interval satisfying the inequality \eqref{ine}, allowing the massless particles to remain supported in the narrow region. In particular, the outer boundary of the shell decreases from $R_1 \simeq 0.69$ for $\Lambda =0$ to $R_1 \simeq0.633$ for $\Lambda= 1$. This behavior is illustrated in Fig.\ref{vpc2}.


\section{First-order perturbations \label{ford}} 
Let $R_0 >0$ denote the inner radius of the matter support. Let $\gamma(r,0)$ be the characteristic function $\gamma(r, \Lambda)$ evaluated at $\Lambda = 0$. Assume that $\gamma(r,0)$ has a local minimum $r_*$ in a vacuum 
region $[R_1, r]$, i.e.,
\begin{equation}
 \partial_r \gamma(r_*,0) = 0 , \ \ \ \text{and}  \ \ \partial_{rr} \gamma(r_*,0) > 0.
\end{equation}
For $\Lambda \neq 0$, we denote by $r_{\Lambda}$ the radius at which $\gamma(r, \Lambda)$ attains its local minimum. In the limit  $\Lambda = 0$, this radius reduces to $r_{\Lambda = 0} = r_* $. Throughout this perturbative analysis, we consider both sign of $\Lambda$ and assume $0 \leq |\Lambda| \ll 1$:
\begin{equation} \label{lips0}
  \gamma_{\Lambda} (r_\Lambda) = \gamma(r_{\Lambda}, \Lambda) = \gamma(r_*, 0) + \Lambda \frac{\partial\gamma(r_{\Lambda}, \Lambda)}{\partial \Lambda}\Big|_{\Lambda=0} + \mathcal{O}(\Lambda^2).
\end{equation}
Let
\begin{equation}
\gamma'(r,\Lambda)
= y'(r,\Lambda) + \frac{1}{r}
= \frac{N(r,\Lambda)}{rD(r,\Lambda)},
\end{equation}
where
\begin{equation}
N(r,\Lambda)
=
1-\frac{3m(r,\Lambda)}{r}
-4\pi r^2 p(r,\Lambda), \quad
D(r,\Lambda)
=
\left(
1-\frac{2m(r,\Lambda)}{r}
-\frac{\Lambda r^2}{3}
\right).
\end{equation}

Let $R_1(\Lambda)$ denote the outer boundary of the matter support, and
let $M(\Lambda)=m_\Lambda(R_1(\Lambda))$ be the total mass.
On $[R_1,r_*]$ we have $m_{\Lambda}(r)=M(\Lambda)$ and $p=0$, 
so $N_{_\Lambda}(r)=1-3M(\Lambda)/r$. Since $\gamma_0$ has a nondegenerate local minimum at $r_*$,
\begin{equation}
  \gamma_{\Lambda}'(r_*(\Lambda)) = \frac{N_{_\Lambda}(r_*(\Lambda))}{r_*(\Lambda)D_{_\Lambda}(r_*(\Lambda))}  = 0.
\end{equation}
Since $D_{_\Lambda} >0$,  $N_{_\Lambda}(r_*(\Lambda))=0$ gives $r_*(\Lambda)=3M(\Lambda)$.


Let's analyze the first-order variation of the characteristic function at the vacuum minimum. We introduce
the dimensionless compactness parameter
\begin{equation}
q(\Lambda)=\frac{M(\Lambda)}{R_1(\Lambda)},
\qquad
q_0=q(0),
\qquad
R=R_1(0).
\end{equation}
In the vacuum region $[R_1,r_*]$, the metric coefficient is
\begin{equation}
D_\Lambda(r)
=
1-\frac{2M(\Lambda)}{r}-\frac{\Lambda r^2}{3}.
\end{equation}
Since the characteristic function satisfies
$\gamma_\Lambda(R_1(\Lambda))=0$, integration of
\begin{equation}
\gamma_\Lambda'(r)
=
\frac{1-3M(\Lambda)/r}{rD_\Lambda(r)}
=
\frac{1}{r}-\frac12\frac{D_\Lambda'(r)}{D_\Lambda(r)}
\end{equation}
gives
\begin{equation}
\gamma_\Lambda(r)
=
\ln\left(\frac{r}{R_1(\Lambda)}\right)
-\frac12\ln\left(
\frac{D_\Lambda(r)}
{D_\Lambda(R_1(\Lambda))}
\right).
\end{equation}

Evaluating this expression at $r_*(\Lambda)=3M(\Lambda)$,
we obtain
\begin{equation}
\gamma_\Lambda(r_*(\Lambda))
=
\ln\bigl(3q(\Lambda)\bigr)
+\frac12\ln
\left[
\frac{
1-2q(\Lambda)-\Lambda R_1(\Lambda)^2/3
}{
1/3-3\Lambda M(\Lambda)^2
}
\right].
\label{eq:vacuum_minimum}
\end{equation}
Using $M(\Lambda)=q(\Lambda)R_1(\Lambda)$ and introducing
\begin{equation}
X(\Lambda)=\frac{\Lambda R_1(\Lambda)^2}{3},
\end{equation}
equation \eqref{eq:vacuum_minimum} becomes
\begin{equation}
\gamma_\Lambda(r_*(\Lambda))
=
\ln(3q(\Lambda))
+\frac12\ln(1-2q(\Lambda)-X(\Lambda))
-\frac12\ln\left(\frac13-9q(\Lambda)^2X(\Lambda)\right).
\end{equation}

Differentiating with respect to $\Lambda$ gives
\begin{align}
\frac{d}{d \Lambda}\gamma_\Lambda(r_*(\Lambda))
={}&
\frac{{\partial_{\Lambda}q}}{q}
-\frac{2\partial_{\Lambda}q+\partial_{\Lambda}X}
{2[1-2q-X]}
+
\frac{
18q (\partial_{\Lambda}q)X
+9q^2(\partial_{\Lambda}X)
}{
2[1/3-9q^2X]
}.
\end{align}
At $\Lambda=0$, we have
\begin{equation}
X(0)=0,
\qquad
\left.
\partial_{\Lambda}X
\right|_{\Lambda=0}=\frac{R^2}{3},
\qquad
\left.
\partial_{\Lambda}q
\right|_{\Lambda=0}= \delta q.
\end{equation}
Consequently,
\begin{align}
\left.
\frac{d}{d\Lambda}
\gamma_\Lambda(r_*(\Lambda))
\right|_{\Lambda=0}
&=\frac{\delta q}{q_0}
-\frac{2\delta q+R^2/3}{2(1-2q_0)}
+\frac{9q_0^2R^2}{2}
\nonumber\\
&=
-\frac{3q_0-1}{q_0(1-2q_0)}\delta q
+\frac{R^2[-1+27q_0^2-54q_0^3]}{6(1-2q_0)}.
\end{align}
Factoring the common coefficient, we obtain
\begin{equation}
\left.
\frac{d}{d\Lambda}
\gamma_\Lambda(r_*(\Lambda))
\right|_{\Lambda=0}
=
-\frac{3q_0-1}{q_0(1-2q_0)}
\left[
\delta q+
\frac{R^2q_0(3q_0-1)(6q_0+1)}{6}
\right].
\label{eq:F}
\end{equation}
By the chain rule,
\begin{equation}
\frac{d}{d\Lambda}
\gamma_\Lambda(r_*(\Lambda))
=
\left.
\frac{\partial\gamma_\Lambda(r)}
{\partial\Lambda}
\right|_{r=r_*(\Lambda)}
+
\gamma_\Lambda'(r_*(\Lambda))
\frac{dr_*}{d\Lambda}.
\end{equation}
Evaluating at $\Lambda=0$ yields
\begin{equation}
\begin{aligned}
\left.
\frac{d}{d\Lambda}
\gamma_\Lambda(r_*(\Lambda))
\right|_{\Lambda=0}
=
\left.
\frac{\partial\gamma_\Lambda(r)}
{\partial\Lambda}
\right|_{\substack{\Lambda=0\\r=r_*}}
=
\delta \gamma(r_*).
\end{aligned}
\end{equation}
We have used the stationary-point condition $\gamma_0'(r_*)=0$.
Consequently, equation \eqref{eq:F} becomes
\begin{equation}
\delta \gamma(r_*)
=
-\frac{3q_0-1}{q_0(1-2q_0)}
\left[
\delta q+
\frac{R^2q_0(3q_0-1)(6q_0+1)}{6}
\right].
\label{eq:u_minimum}
\end{equation}

Since $1/3<q_0<1/2$, the coefficient
$(3q_0-1)/[q_0(1-2q_0)]$ is strictly positive.
Therefore,
\begin{equation}
\delta \gamma(r_*)<0
\quad\Longleftrightarrow\quad
\delta q>
-\frac{R^2q_0(3q_0-1)(6q_0+1)}{6}.
\label{eq:sign_criterion}
\end{equation}

\subsection{ Highly relativistic thin shells}
In \cite{andreasson2008sharp,andreasson2007static}, Andr{\'e}asson proved that any static solution of the spherically symmetric Einstein Vlasov system for which the energy density $\rho \geq0$, the radial and tangential pressures, $p_r\geq0$ and $p_T$ satisfy 
\begin{equation} \label{to}
p_r+2p_T \leq \rho.    
\end{equation}
For massless Vlasov matter, the stress-energy tensor is
trace-free, and hence
$\rho=p_r+2p_T.$
Moreover, Andr{\'e}asson proved that in the thin-shell limit the radial pressure $p_r$ carries no surface contribution \cite{andreasson2008sharp,andreasson2007static, andreasson2009bounds}. For the regular shells approaching this limit, $p_r$ is small but not identically zero. In addition, let 
$(f^i,\mu^i)$ be a sequence of shell solutions with
support in $[R_0^i,R_1^i]$ such that
\begin{equation*}
\frac{R_1^i}{R_0^i}\to 1,
\qquad
R_0^i\to 0,
\qquad \text{as } i\to\infty,
\end{equation*}
and let $M^i$ denote the corresponding ADM mass,
Then
\[
\lim_{i\to\infty}\frac{2M^i}{R_1^i}=\frac{8}{9}.
\]
The bound that obtained for $2m/r$ is sharp in the sense that the outer compactness approaches $8/9$ as the shells become thinner. In such a shell, the limiting radial-pressure measure is zero. More precisely, in the thin-shell limit, 
\begin{equation}
\|P\|
=\int_{I}4\pi r^2p_r(r)\,dr
\to0.
\end{equation}
where $I$ represents the shell interval.
In the massless Einstein-Vlasov system with vanishing cosmological constant, the existence of such a shell is numerically established for sufficiently large redshift parameter $y_0$ \cite{andreasson2017models}. In the following proposition, we prove that $p_r$ also has zero measure in the thin-shell limit in the presence of a non-vanishing cosmological constant.

\begin{proposition}[$p_r$ measure vanishes in the thin-shell limit]
Fix $\Lambda\in\mathbb{R}$. Let 
$(f^i,\mu^i)$ be a sequence of shell solutions of the static,
spherically symmetric solutions of the massless Einstein-Vlasov
system.  Suppose that the matter shells
under consideration are supported in
\[
I=[R_0^i,R_1^i],
\quad \text{with} \quad \frac{R^i_1}{R^i_0} \to 1,
\quad
R_0^i\to R,
\quad \text{as } i\to\infty.
\]

Assume that the distribution function is nonnegative and satisfies
the cutoffs
\[
f(r,w,L) \neq0
\quad\text{only if} \quad  \
E<E_{0}\ \text{and}
\ L\geq L_0>0,
\]
where
\[
E
=e^{\mu(r)}
\sqrt{w^2+\frac{L}{r^2}}.
\]
Recall that
\begin{equation}
\gamma(r) 
=y(r)
-\frac12\log\left(\frac{L_0}{r^2}\right), \quad y(r) =  \log E_0-\mu(r)
\end{equation}
Suppose that
\[
\gamma(R_0)=0,
\qquad
\gamma(r) \geq0
\quad\text{on }I.
\]
Assume also that $m\geq0$ 
and that there is a constant $c_{\Lambda}>0$ such that 
\begin{equation} \label{ffo}
D(r)
:=1-\frac{2m(r)}r-\frac{\Lambda r^2}{3}>c_{\Lambda}
\quad\text{on }I.
\end{equation}
Then the radial-pressure measures associated with this shell satisfy
\[
\int_I 4\pi r^2 p_r(r) dr
\rightarrow0
\qquad\text{as } R^i_1\to R^i_0.
\]
\end{proposition}

\begin{proof}
Set
\[
\varepsilon(r,w,L):=\sqrt{w^2+\frac{L}{r^2}}.
\]
The energy density and radial pressure are given by
\[
\rho(r)
=\frac{\pi}{r^2}
\int_{\mathbb{R}}\int_0^\infty
\varepsilon\,f(r,w,L)\,dL\,dw,
\]
and
\[
p_r(r)
=\frac{\pi}{r^2}
\int_{\mathbb{R}}\int_0^\infty
\frac{w^2}{\varepsilon}\,
f(r,w,L)\,dL\,dw.
\]

On the support of $f$, the energy and
angular-momentum cutoffs imply
\[
\varepsilon^2\leq e^{2y_{(r)}},
\qquad
L\geq L_0.
\]
Consequently,
\[
\frac{L}{r^2\varepsilon^2}
\geq
\frac{L_0}
{r^2e^{2y(r)}}
=e^{-2\gamma(r)}.
\]
Since $\varepsilon^2=w^2+L/r^2$, it follows that
\[
0\leq\frac{w^2}{\varepsilon^2}
=1-\frac{L}{r^2\varepsilon^2}
\leq1-e^{-2\gamma(r)}.
\]
Multiplying by $\varepsilon f$ and integrating yields
\[
0\leq p_r(r)
\leq
\left(1-e^{-2\gamma_{(r)}}\right)
\rho_{(r)}
\leq2\gamma_{(r)}\rho(r),
\]
where the last inequality follows from
$1-e^{-2x}\leq2x$ for $x\geq0$.
Then multiplying by $4\pi r^2$ and integrating on $I$ we obtain
\begin{align}
 0\leq \int_{I}4\pi r^2 p_r(r) dr
&\leq 2\gamma{(r)} \int_{I}4\pi r^2\rho(r) dr\\
&\leq 2\gamma{(r)} \Delta M \label{seal}
\end{align}
where $\Delta M
=m(R^i_1)
-m(R^i_0)$.

We next estimate $\gamma$ uniformly on the shell.
The static field equations give
\begin{equation} \label{fiee}
\mu'(r)
=\frac{m(r)/r^2 +4\pi r p_r(r)-\Lambda r/3}{D(r)}.
\end{equation}
Therefore,
\begin{equation}
\gamma'(r)
= \frac1r-\frac{m(r)/r^2
+4\pi r p_r(r)}{D(r)}
+\frac{\Lambda r}{3D(r)}.
\end{equation}

The middle term is nonpositive. If $\Lambda\leq0$, this gives
\[
\gamma'(r)\leq\frac1r.
\]
If $\Lambda>0$, with
$D > c_{\Lambda}$ we obtain
\[
\gamma'(r)
\leq\frac1r+\frac{\Lambda r}{3c_{\Lambda}}.
\]
Thus, writing $\Lambda_+:=\max\{\Lambda,0\}$, both cases imply
\begin{equation} \label{bog}
\gamma'(r)
\leq\frac1r+\frac{\Lambda_+r}{3c_{\Lambda}},
\end{equation}
where, when $\Lambda\leq0$, $c_{\Lambda}$ may be any positive constant.

Integration from $R^i_0$, using
$\gamma(R^i_0)=0$, gives
\[
0\leq\gamma(r)
\leq
\log\frac{r}{R^i_0}
+\frac{\Lambda_+}{6c_{\Lambda}}
\left(r^2-R_{0,i}^{2}\right).
\]
In particular,
\[
0\leq
\eta^i
:=\sup_{r\in I}\gamma(r)
\leq
\log\frac{R^i_1}{R^i_0}
+\frac{\Lambda_+}{6c_{\Lambda}}
\left(R_{1,i}^{2}-R_{0,i}^{2}\right)
\rightarrow0, \quad as \quad R^i_1 \to R^i_0
\]
The mass equation
\begin{equation} \label{mpr}
m'(r)=4\pi r^2\rho(r)
\end{equation}
implies that the mass of the shell is
\[
\Delta M
=m(R^i_1)
-m(R^i_0)=
\int_{I}4\pi r^2\rho(r)\,dr\]
Since $m(R^i_0)\geq0$ and
$D(R^i_1)>0$,
\[
0\leq\Delta M
\leq m(R^i_1)
<
\frac{R^i_1}2
\left(1-\frac{\Lambda R_{1,i}^{2}}{3}\right).
\]
The convergence $R^i_1<\infty$ and the fact that $\Lambda$ is fixed therefore imply
$\Delta M\leq C$ for some constant $C$.
Combining this bound with the estimate \eqref{seal} yields
\[
0\leq
\int_{I}4\pi r^2p_r(r)\,dr
\leq
2\eta^i\Delta M
\leq2C\eta^i
\to0.
\]
This proves the asserted convergence of the radial-pressure
measures.
\end{proof}


The $\theta\theta$ component of the Einstein equation is written as
\begin{align}
8\pi p_T = e^{-2\lambda}\left[\mu'' + \mu'^2 - \mu'\lambda' + \frac{\mu' - \lambda'}{r}\right] + \Lambda. \label{pt0}
\end{align}
Combining \eqref{ffo} with \eqref{mpr} and \eqref{pt0} we obtain
\begin{align}
\,4\pi\rho\, \label{jo1} e^{\lambda} &= -\left(\frac{\sqrt{D}}{r}\right)' - \frac{\sqrt{D}}{r^{2}} + \frac{m/r^{3} - \Lambda/3}{\sqrt{D}} \\
8\pi p_T\, e^{\lambda} &= \left(\sqrt{D}\,\mu' + \frac{\sqrt{D}}{r}\right)' + \sqrt{D}\left(\mu'^{2} + \frac{\mu'}{r} + \frac{1}{r^{2}}\right) + \frac{\Lambda}{\sqrt{D}} \label{jo2}
\end{align}
In the thin-shell interval, where the radial pressure measure vanishes, multiplying \eqref{to}  by $4\pi r^2$  and integrating over $I$ yields
\begin{equation} \label{t01}
 \int_I 4 \pi r^2(\rho -2p_T ) dr = \int_{I} 4 \pi r^2 p_r  dr \to  0.  
\end{equation}
Subtracting \eqref{jo2} from \eqref{jo1}, we
obtain on the matter layer $[R^i_0,R^i_1]$ the exact identity
\begin{equation}\label{eq:rho2pT}
  4\pi r^2\,(\rho-2p_T)\,e^{\lambda}
  =-\Bigl(r^2 Q(r)\Bigr)'+h(r)
\end{equation}
where
\begin{equation}\label{eq:hdef}
  h(r):=-{2\sqrt D}- r^2\sqrt D\Bigl(\mu'^2+\frac{\mu'}{r}\Bigr)
        +\frac{m/r-4r^2\Lambda/3}{\sqrt D}+ 2rQ(r), \qquad Q(r) := \sqrt D\,\mu'+\frac{2\sqrt D}{r}.
\end{equation}
The function $h$ contains neither $\rho$ nor $p_T$, which become unbounded as
the shell becomes thin.
\begin{lemma}\label{lem:hbound}
Consider a regular static, spherically symmetric massless Einstein Vlasov shell supported in the thin-shell interval  $I_i=[R^i_0,R^i_1]$, where $0<R^i_0<R^i_1$. Assume that 
\[
m_i(R_0^i)=0,\qquad
p_{r,i}(R_0^i)=0,\qquad
M_i:=m_i(R_1^i),
\]
and
\[
D_i(r):=
1-\frac{2m_i(r)}r-\frac{\Lambda r^2}{3}
\geq c_\Lambda>0
\qquad\text{for }r\in I_i.
\]

Set $\Lambda_+:=\max\{\Lambda,0\}$ and
\begin{equation}\label{eq:Cmu}
F:=\left(1+\frac{|\Lambda|(R^i_{1})^{2}}{3}\right)^{1/2}, \qquad
P_*:=
\frac{M}{4\pi (R^i_{0})^{2}}
\left(
\frac1{R^i_0}
+\frac{2\Lambda_+R^i_1}{3c_\Lambda}
\right),
\end{equation}
\begin{equation}
C_\mu:=
\frac1{c_\Lambda}
\left(
\frac{M}{(R^i_{0})^{2}}
+4\pi R^i_1P_*
+\frac{|\Lambda|R^i_1}{3}
\right), \qquad C_Q:=F(R^i_1C_\mu+2). 
\end{equation}
Then throughout $I_i$,
\[
0\leq p_{r,i}\leq P_{*},
\qquad
|\mu_i'|\leq C_{\mu},
\qquad
|rQ_i(r)|\leq C_{Q},
\]
and
\begin{equation}\label{eq:hbound}
\begin{aligned}
|h_i(r)|\leq K:={}&
2F
+F\left((R_1^i)^2C_{\mu}^2
          +R_1^iC_{\mu}\right)\\
&+\frac{1}{\sqrt{c_\Lambda}}
\left(
\frac{M_i}{R_0^i}
+\frac{4|\Lambda|(R_1^i)^2}{3}
\right)
+2C_{Q}.
\end{aligned}
\end{equation}
consequently,
\begin{equation}\label{eq:hint}
  \Bigl|\int_{R^i_0}^{R^i_1}h_i(r)\,dr\Bigr|\le K\,(R^i_1-R^i_0) \rightarrow0 \quad \text{as}\quad R_0^i,R_1^i\longrightarrow R>0
\end{equation}
\end{lemma}

\begin{proof}
Since $m_i'=4\pi r^2\rho\ge0$ and $m_i(R^i_0)=0$, we have $0\le m_i(r)\le M_i$ on
$I_i$. Together with $r\ge R^i_0$, this gives
\begin{equation}\label{eq:mbounds}
  0\le\frac{m_i}{r^3}\le\frac{M_i}{(R^i_{0})^{3}}.
\end{equation}
Moreover $D_i\le1+|\Lambda|r^2/3\le F^2$, so $\sqrt c_{\Lambda}\le\sqrt D_i\le F$.\\

\emph{Bounds on $p_{r,i}$ and $\mu_i'$.}
The radial field equation is
\[
\mu_i'
=\frac{m_i/r^2+4\pi rp_{r,i}-\Lambda r/3}{D_i}.
\]
Set
\[
S:=\frac{\Lambda_+R^i_1}{3c_\Lambda}.
\]
Since $m_i,p_{r,i}\geq0$ and $D_i\geq c_\Lambda>0$, and using the bound on of $\gamma'$ in \eqref{bog} we have
\[
\mu_i'\geq-S
\qquad\text{on }[R^i_0,R^i_1].
\]
For massless Vlasov matter, the anisotropic Tolman-Oppenheimer-Volkoff (TOV) equation \cite{andreasson2017models} reads
\[
p_{r,i}'=-(\rho_i+p_{r,i})\mu_i'+\frac{2(p_{T,i}-p_{r,i})}{r}.
\]
With $\rho_i=p_{r,i}+2p_{T,i}$, the TOV equation becomes
\[
p_r'=-(\rho+p_r)\mu'+\frac{\rho-3p_r}{r}.
\]
Using $0\leq p_{r,i}\leq\rho_i$ and $r\geq R^i_0$, we obtain
\[
p_{r,i}'
\leq S(\rho_i+p_{r,i})+\frac{\rho_i}{r}
\leq\left(2S+\frac1{R^i_0}\right)\rho_i.
\]
Since $p_{r,i}(R^i_0)=0$, integration gives
\[
\begin{aligned}
p_{r,i}(r)
&\leq
\left(2S+\frac1{R^i_0}\right)
\int_{R^i_0}^{r}\rho_i(s)\,ds\\
&\leq
\frac{1}{4\pi (R^i_{0})^{2}}
\left(2S+\frac1{R^i_0}\right)
\int_{R^i_0}^{r}4\pi s^2\rho_i(s)\,ds\\
&\leq
\left(2S+\frac1{R^i_0}\right)
\frac{M_i}{4\pi (R^i_{0})^{2}},
\end{aligned}
\]
where we used $m_i'=4\pi r^2\rho_i$ and
$0\leq m_i(R^i_0)\leq m_i(r)\leq M_i$.
Thus
\[
0\leq p_i(r)\leq
P_*:=
\frac{M_i}{4\pi (R^i_{0})^{2}}
\left(
\frac1{R^i_0}
+\frac{2\Lambda_+R^i_1}{3c_\Lambda}
\right).
\]
Returning to the radial field equation, we conclude that
\[
\begin{aligned}
|\mu_i'(r)|
&\leq
\frac1{c_\Lambda}
\left(
\frac{m_i}{r^2}
+4\pi r p_{r,i}
+\frac{|\Lambda|r}{3}
\right)\\
&\leq
\frac1{c_\Lambda}
\left(
\frac{M_i}{(R^i_{0})^{2}}
+4\pi R^i_1P_*
+\frac{|\Lambda|R^i_1}{3}
\right)
=:C_\mu.
\end{aligned}
\]\\

\emph{Bound on $Q_i$.}
Since
\[
rQ_i(r)=r\sqrt{D_i(r)}\,\mu_i'(r)+2\sqrt{D_i(r)},
\]
the bounds $\sqrt{D_i(r)}\leq F$, $|\mu_i'(r)|\leq C_\mu $,
and $r\leq R^i_1$ imply
\[
|rQ_i(r)|
\leq F(R^i_1C_\mu+2) =: C_Q.
\]

\emph{Bound on $h_i$.} We estimate the three terms in \eqref{eq:hdef} separately:
\[
  \Bigl|{2\sqrt D_i}\Bigr|\le {2F}{(R^i_{0})^{2}},\qquad
  \Bigl|r^2\sqrt D_i\Bigl(\mu_i'^2+\frac{\mu_i'}{r}\Bigr)\Bigr| \leq F\left((R_1^i)^2C_{\mu}^2+R_1^iC_{\mu}\right)\\,
\]
\[
  \Bigl|\frac{m_i/r-4r^2\Lambda/3}{\sqrt D_i}\Bigr|
  \le \frac{1}{\sqrt{c_\Lambda}}
\left(
\frac{M_i}{R_0^i}
+\frac{4|\Lambda|(R_1^i)^2}{3}
\right), \qquad |2rQ_i(r)|
\leq 2F(R^i_1C_\mu+2)
\]
combining these estimates gives \eqref{eq:hbound}. Integrating this bound over $I$ then gives \eqref{eq:hint}.
\end{proof}

Then, since $h(r)$ is bounded by Lemma \ref{lem:hbound}, integrating \eqref{eq:rho2pT} over $[R_0^i,R_1^i]$ reduces to the following:

\begin{equation}\label{eqint}
\int_{R^i_0}^{R^i_1} 4\pi r^2\,(\rho-2p_T)\,e^{\lambda} dr =  -\int_{R^i_0}^{R^i_1} \Bigl(r^2 \Bigl(\sqrt D\,\mu'+\frac{2\sqrt D}{r}\Bigr)\Bigr)' dr= 0
\end{equation}
\begin{equation} \label{etd}
\Rightarrow
\,\frac{M/R^{2} - \Lambda R/3}{D_2} + \frac{\Lambda R/3}{D_1} + \frac{2(D_2 - D_1)}{R} = 0,
\end{equation}
where
\begin{equation} \label{xdif}
D_1 = \sqrt{1 - \frac{\Lambda R^{2}}{3}}, \qquad D_2 = \sqrt{1 - \frac{2M}{R} - \frac{\Lambda R^{2}}{3}}.
\end{equation}
We used the fact that $R_0^i\to R>0$, $R_1^i\to R$, $m(R_0^i)= 0$ and $m(R_1^i)=M^i\to M$.
Hence, in terms of $q(\Lambda)$ and $X(\Lambda)$, the equation \eqref{etd}  simplifies to
\begin{equation}
\frac{2-3X(\Lambda)}
{\sqrt{1-X(\Lambda)}}
=
\frac{2-3q(\Lambda)-3X(\Lambda)}
{\sqrt{1-2q(\Lambda)-X(\Lambda)}}.
\label{eq:dimensionless_junction}
\end{equation}
For nontrivial $q \neq0$,
\begin{equation}
q(X)
=
\frac{2(2-3X(\Lambda)}
{9(1-X(\Lambda)}, \qquad \frac{\partial q(X)}{\partial X}
=
-\frac{2}
{9(1-X(\Lambda))^2}.
\label{eqoq}
\end{equation}

At $\Lambda=0$, $X(\Lambda)=0$, we readily obtain  
\begin{equation} \label{b12}
q(0)= \frac{M}{R} =\frac{4}{9}, \qquad \delta q=\left.\partial_{\Lambda}q\right|_{\Lambda=0} = -\frac{2R^2}{27}.
\end{equation}
Using \eqref{b12} in \eqref{eq:u_minimum}, we obtain
$\delta \gamma(r_*) = -\frac{R^2}{9}<0$. Then for $|\Lambda|$ sufficiently small,
\begin{equation} \label{finalc}
\operatorname{sgn}\bigl(\gamma_\Lambda(r_\Lambda)
-\gamma_0(r_*)\bigr)
=-\operatorname{sgn}(\Lambda),
\qquad \Lambda\ne0 \quad \text{and} \quad R^i_0 \to R^i_1.
\end{equation}
Thus within the idealized thin-shell model, $\Lambda > 0$ lowers the local minimum of $\gamma$, whereas $\Lambda < 0$ raises it. This behavior is consistent with our numerical behavior that positive $\Lambda$ favors shell formation, while negative $\Lambda$ suppresses it. An analytical extension to the corresponding smooth family remains open.
Transferring the local sensitivity of the idealized thin shell to smooth shells needs extra control of derivatives with respect to \(\Lambda\).
Convergence of shell configurations at fixed \(\Lambda\) does not justify passing to the limit in their derivatives with respect to \(\Lambda\). Such control can be attained through adequate \(C^1\) convergence in \(\Lambda\). More specifically, when
\begin{equation}
\lim_{i\to0}\partial_\Lambda q_i(0)
= -\frac{2R^2}{27}.
\end{equation}

\section*{Acknowledgments}
I.B-D., N.M.Y., and G.W. are supported in part by an Ariel University intramural grant RA2500000286. Gilbert Weinstein is supported in part by ISF grant 1119/26.

\FloatBarrier
\begingroup
\small
\setlength{\bibitemsep}{0.6\baselineskip}
\printbibliography
\endgroup

\end{document}